\documentclass[twocolumn]{aastex701}
\usepackage{amsmath}    
\usepackage{amssymb}
\usepackage{amsthm}

\newcommand{\epo}{\texttt{epochalypse}}

\begin{document}

\title{Wrong Period Detections in Gaia DR4 Astrometric Time Series: Anticipating Scanning-Law Aliases in Periodogram Searches for Astrometric Companions}

\author[orcid=0000-0001-8183-459X]{Victor Ramirez Delgado}
\affiliation{Center for Computational Astrophysics, Flatiron Institute, New York}
\email[show]{vramirezdelgado@flatironinstitute.org}  

\author[orcid=0000-0001-9907-7742]{Megan Bedell} 
\affiliation{Center for Computational Astrophysics, Flatiron Institute, New York}
\email{mbedell@flatironinstitute.org}  

\author[orcid=0000-0003-0174-0564]{Andrew R. Casey}
\affiliation{Center for Computational Astrophysics, Flatiron Institute, New York}
\affiliation{School of Physics and Astronomy, Monash University, VIC 3800, Australia}
\email{acasey@flatironinstitute.org}  

\author[orcid=0000-0003-4755-584X]{Daniel A. Yahalomi}
\affiliation{Kavli Institute for Astrophysics and Space Research, Massachusetts Institute of Technology, Cambridge, MA 02139, USA}
\email{yahalomi@mit.edu}

\author[orcid=0000-0003-0872-7098]{Adrian M. Price-Whelan}
\affiliation{Center for Computational Astrophysics, Flatiron Institute, New York}
\email{aprice-whelan@flatironinstitute.org}  

\author[orcid=0000-0001-6220-3266]{Berry Holl}
\affiliation{Department of Astronomy, University of Geneva, Chemin Pegasi 51, 1290 Versoix, Switzerland}
\affiliation{Department of Astronomy, University of Geneva, Chemin d'Ecogia 16, 1290 Versoix, Switzerland}
\email{berry.holl@unige.ch} 

\begin{abstract} 
\textit{Gaia} DR4 epoch astrometry enables the discovery of unseen companions from planets to stellar-mass black holes, and has already yielded thousands of exoplanet candidates. Given the data volume, inspecting each time series individually is mostly unfeasible, meaning we must rely on period-search pipelines normally consisting of a periodogram. However, wrong period detections could bias planet and unseen-companion demographics. We explore how the unevenly spaced observations, along with \textit{Gaia}'s scanning law, produce aliases in astrometric periodograms. We define the spectral window of the astrometric time series and identify its most significant frequencies as a function of sky position, which are the most likely to produce wrong period detections. Using mock DR4 catalogs, we test our criterion to flag alias peaks in the periodogram, and find that aliases explain 83\% of the wrong periods in the simulated data. We also show that the wrong 76 and 96 days orbital solutions for Gaia-5\,b reported in the DR4 exoplanet candidate catalog are caused by an alias of its true 359 day orbit with a scanning-law frequency and by a spectral window artifact. A two-harmonic periodogram recovers the true period in both Gaia-5\,b and several of the wrong-period systems in the mock catalog. We recommend careful examination of astrometric periodograms to vet any wrong periods caused by aliases. Although the focus of this work is on planetary companions, these aliases depend only on the sampling and scan angles, which can affect any period search in DR4 astrometry.
\end{abstract}


\section{Introduction} 

The recently released \textit{Gaia} Data Release 4 (DR4) provided a list of $\approx 8200$ astrometric planet candidates \citep{Sozzetti2026, Segransan2026}. The data contains an unprecedented volume of astrometric time series for an immense number of targets, which means that the number of exoplanet candidates will only continue to grow as more analysis is performed on the observations (estimated exoplanet yields ranged from $\approx 1{,}000$ to $\approx 21{,}000$ systems; \citealp{casertano2008, Perryman:2014}). \textit{Gaia} astrometry is most sensitive to detecting long-period companions \citep{Perryman:2014,Penoyre:2022,Wallace:2025}, probing a new area of orbital parameters unavailable through other planet detection methods. Additionally, DR4 has produced 2092 astrometric brown-dwarf candidates \citep[30--100\,$M_\mathrm{Jup}$;][]{Segransan2026}, out of tens of thousands expected detections \citep[28{,}000--42{,}000 for the five-year mission;][]{Holl2022}, and 26 high-confidence binaries with dormant black holes, with 23 of them being new detections \citep{Mazeh2026}, with a predicted yield of $\sim$30--300 for the extended ten-year mission \citep{Chawla2022}.
    
Algorithms to search for unseen companions usually consist of a period search pipeline, used to find a companion's likeliest orbital period, and followed by a Bayesian model to sample over the orbital and single-star parameters. Techniques such as 
\texttt{jaxoplanet} \citep{Hattori2025},
\texttt{harv} \citep{Price-Whelan:2026}, 
\texttt{kepmodel} \citep{Delisle2022},
\texttt{kima} \citep{Baycroft2026}, 
\texttt{octofitter} \citep{Thompson:2023},
\texttt{orbitize!} \citep{Blunt2020, DoO2026}, and
\texttt{ExoPlanetLab} \citep{Hobbs2026}
 have been developed to perform the period search and orbit fitting in preparation for DR4. Additionally, mock catalogs based on expected DR4 astrometric time series from \cite[hereafter LW26]{Lammers2026} and \epo\ \citep{Yahalomi2026} have been developed to test the planet searching algorithm on a benchmark population to make predictions on the expected exoplanet yields and test planet searching techniques.

A major factor to understand in the early stages of DR4 is the false-positive rates caused by spurious period detections. Previous studies from \textit{Gaia}'s data release 3 (DR3) showed that the satellite's scanning-law caused spurious periods associated with the 63-day precession period $P_p$ and the yearly cycle. \cite{GaiaCollaboration2023} found that their sample of spectroscopic binaries was contaminated by solutions with periods around $P_p$. \cite{Halbwachs2023} and \cite{holl2023} discovered the same issue for the case of astrometric solutions for binaries and sub-stellar companions, where the preferred orbital solutions yield periods around one year, half a year, $P_p$ and its harmonics. \cite{Holl2023scanlaw} presented a detailed study of spurious periodicities caused by the scanning-law for DR3 photometric and astrometric data. Scanning-law induced periods are already a concern in the DR4 data, as noted in \cite{Janssens2026}, where in their search for OB+black hole candidates they reject periods that lie within 1--2\% of a scanning-law period $f_{m,n}$.
    
Recently, in the simulated planet search \epo\ catalog, \cite{Yahalomi2026} recovered a population of periods that fall along the artifacts flagged by \cite{Holl2023scanlaw}. \cite{Yahalomi2026} showed that this issue is present in both the \epo\ and \cite{Lammers2026} catalogs, where these wrong periods are most noticeable in the injected period vs. recovered periods space (their Figure 8), with recovered periods similar to those induced by the scanning-law. Therefore, we expect that this issue of detecting wrong periods could be prevalent in DR4, especially when the underlying true signals are unknown. Planet hunters should then approach with care how they construct their period search pipelines, as this problem is not limited to periodogram techniques, but also to parameter sampling techniques such as the ones used by \cite{holl2023} and \cite{Lammers2026}. An exoplanet population polluted by wrong period detections might then lead to erroneous interpretations of planet demographics, which can trickle into other areas such as planet formation theories, making it a priority to understand what gives rise to mischaracterized orbital periods in DR4.  

In this paper, we will explore in depth how the combination of \textit{Gaia}'s scanning-law time sampling and scan angles induce aliases in astrometric  periodograms. As we will show, these two effects create peaks in the spectral window of the periodogram at the scanning-law frequencies. We develop synthetic time series to demonstrate this effect by computing their periodogram using \texttt{kepmodel} \citep{Delisle2022} and \texttt{harv} \citep{Price-Whelan:2026}. Then we explore the dependence of these spectral window signatures as a function of the location in the sky, by using a HEALPix grid with \textit{Gaia}'s predicted astrometric time  series. We analyze the wrong period detections flagged in \cite{Yahalomi2026} and determine the scanning-law frequencies that cause the recovered periods to be mischaracterized. We illustrate this issue in a real DR4 astrometric time series for Gaia-5\,b by explaining the spurious periods found for this data set as aliases. Although our analysis focuses on the context of detecting planetary companions because we make use of \epo\ and LW26 mock catalogs, we note that many of the issues raised would likely be applicable to the search of unseen (or faint compact) companions in general (like black holes and neutron stars).

The paper is structured in the following way: Sect. \ref{sec:math_demo} presents a mathematical description of the interactions between the window function, scanning-law and astrometric signals for \textit{Gaia}'s along-scan time series and how we calculate the spectral window for the astrometric periodogram. Sect.~\ref{sub:spec_healpix} computes the main sidelobes for each pixel of our HEALPix grid, Sect.~\ref{sec:sec3} matches them to the wrong periods recovered in \epo\ and LW26, and Sect.~\ref{sub:gaia5b} applies our analysis to the real DR4 time series of Gaia-5\,b. Sect. \ref{sec:conclusions} presents the discussion on the implications of our results for planet searching efforts and the conclusions of our study.

\section{Periodogram Methods for Astrometry}\label{sec:math_demo}

Periodogram techniques are prevalent in many fields of astronomy. The most common approach is the Lomb-Scargle periodogram \citep{lomb1976, scargle1982}, used to estimate the power spectrum of an unevenly spaced time series. Even though the Lomb-Scargle periodogram is widely used across many time-domain areas of astronomy, it is well established that it is prone to aliasing and false signals \citep[see][for a detailed discussion on the principles and shortcomings of the Lomb-Scargle]{VanderPlas2018, Scargle2026}.

For the case of \textit{Gaia}'s astrometric time series, a standard Lomb-Scargle periodogram approach is not well adapted \citep{holl2023}. Although the reported along-scan (AL) time series from DR4 are one dimensional, they trace two-dimensional motion in the right ascension (RA) and declination (Dec). The additional dependence on the scan angle $\psi$ creates another complication in the form of a modulated signal, which the Lomb-Scargle periodogram is not designed to handle. Therefore, a modification that addresses the geometry of the motion traced by the AL time series is needed to compute an accurate periodogram. Nevertheless, we will show that even these different periodogram implementations are still sensitive to similar issues as the one found in the Lomb-Scargle.

\subsection{Periodogram Implementations}\label{sub:periodograms}

\citet{Delisle2022} presented a periodogram adapted to \textit{Gaia} AL astrometry, which we refer to as the \emph{astrometric periodogram}. At each trial frequency $f$, the single-star model is extended with the AL projection of a circular orbit, $\{\cos 2\pi ft,\ \sin 2\pi ft\}\times\{\sin\psi,\ \cos\psi\}$, and the power is the fractional reduction in $\chi^2$,
\begin{equation}
p(f) = \frac{\chi^2_0 - \chi^2(f)}{\chi^2_0},
\label{eq:power}
\end{equation}
where $\chi^2_0$ is the $\chi^2$ of the single-star fit. Since $\chi^2(f)\le\chi^2_0$, $p(f)$ ranges from 0 to 1. $p=0$ means the trial orbit at $f$ does not improve the single-star fit, while $p=1$ means that it accounts for all of the single-star $\chi^2$. The technique is implemented as part of \texttt{kepmodel}\footnote{\url{https://gitlab.unige.ch/jean-baptiste.delisle/kepmodel}}, and is also incorporated in the DR4 exoplanet pipeline to identify the initial orbital period of each candidate \citep{Sahlmann2026}.

Another fast periodogram alternative is a marginal likelihood approach. \cite{Price-Whelan:2026} introduced \texttt{harv}\footnote{\url{https://github.com/adrn/harv}}, an open-source \textsc{jax}-based Python package that generates posterior samples of Keplerian orbital parameters from radial velocities, \textit{Gaia} epoch astrometry, or both. For the astrometric case, \texttt{harv} models the AL positions as the five-parameter single-star model plus a Keplerian photocenter orbit written in terms of the Thiele-Innes constants (as in Equation ~\ref{eq:wmodel}). Because the model is linear in the five astrometric parameters and in $A$, $B$, $F$, $G$, these can be marginalized analytically, leaving only the nonlinear parameters ($P$, $e$, and the orbital phase) to be sampled. As in its predecessor \texttt{The Joker} \citep{Price-Whelan:2017}, \texttt{harv} evaluates this marginal likelihood over a large set of samples drawn from the prior and uses rejection sampling to return independent posterior samples, even when the posterior is highly multimodal in period. \texttt{harv} also supports a Fourier-series representation of the orbit that is linear in all parameters except $P$, which makes the marginal likelihood as a function of period closely analogous to a periodogram. The trial model can contain $K$ harmonics, where $K\ge2$ can capture part of the non-sinusoidal signal of an eccentric orbit. We refer to this as the \emph{marginal likelihood periodogram}, and plot it as the log ratio of the marginal likelihood of the model with a trial orbit at $f$ to that of the single-star model alone $\Delta\ln L(f)=\ln\mathcal{L}(f)-\ln\mathcal{L}_0$. The linear parameters are marginalized over Gaussian priors, with $\sigma_\mathrm{amp}=10$\,mas on each Fourier amplitude, $\sigma_\varpi=100$\,mas on the parallax, and $\sigma_\mathrm{pos}=10$\,mas and $\sigma_\mu=10$\,mas\,yr$^{-1}$ on the RA and Dec position offsets and proper motions. Positive values in $\Delta\ln L(f)$ favour an orbit at $f$, and it can reach negative values because marginalizing adds an Occam penalty for the extra amplitude parameters \citep[see ][for more details]{Price-Whelan:2026}.

Even though these techniques are different from a Lomb-Scargle periodogram, they will still be sensitive to similar type of issues, as shown below. In Sect. \ref{sub:scan_frequencies} we discuss the frequencies which give rise to alias and in Sect. \ref{sub:spec_window} we explore how the spectral window function for the astrometric time series interacts with the scanning-law and with a real astrometric signal. The modulation between these terms in frequency space can therefore give rise to artifacts that resemble the signature of a companion using these periodogram techniques, just how it happens in the Lomb-Scargle periodogram case.

\subsection{\textit{Gaia}'s Scanning-law Frequencies}\label{sub:scan_frequencies}

\cite{Holl2023scanlaw} found that the frequencies at which spurious peaks appeared in \textit{Gaia} DR3 time series were
\begin{equation}\label{eq:holl3}
  \frac{365.25\,\mathrm{days}}{P} = 5.8\,m + n = f_{m,n},
\end{equation}
where $n$ marks the number of cycles per year, $m$ the number of cycles per precession period, and $5.8\,\mathrm{yr}^{-1}$ is the precession frequency of the spin axis (63 days). The values of $n$ and $m$ tend to be small integers. These frequencies were not only numerous in their recovered distribution, but many of them also appeared as significant peaks based on their false-alarm probability (FAP) levels in the photometric data \citep[Fig. 17 from][]{Holl2023scanlaw}. Therefore, we expect these frequencies to produce aliasing peaks in the periodogram due to \textit{Gaia}'s dominant scanning-law periods.

A major distinction of this work from \cite{Holl2023scanlaw} is that the latter traced these spurious periods to a signal present in the data rather than to aliasing. For example, a close optical pair or the core of a galaxy biases the measured image position by an amount that depends on the scan angle $\psi$. Because $\psi$ evolves in time according to the scanning-law, this bias becomes a periodic signal in the time series at frequencies $f_{m,n}$. These spurious signals would have periodogram peaks at exactly $f_{m,n}$. Meanwhile, an alias would be caused as a result of the irregular sampling along with the time evolution of $\psi$ causing alias peaks around a true signal with frequency $f_0 = 1/P_0$. In order to anticipate where such aliases occur, we calculate the spectral window of the astrometric periodogram below.

\subsection{Determining the spectral window of the astrometric time series}\label{sub:spec_window}


First, we summarize the idea of the spectral window as the Fourier transform of the window function $W(t)$. Assuming a time series $y_\text{obs}$ traces a continuous signal $y(t)$ at observations taken at intervals $W(t) = \sum_i \delta(t-t_i)$, we write

\begin{equation}
    y_\text{obs}(t) = y(t) W(t).
    \label{eq:y_obs}
\end{equation}
\noindent Taking its Fourier transform results in

\begin{equation}
\mathcal{F}\lbrace y_\text{obs}\rbrace(f) = \hat{y}_\text{obs}(f) = (\hat{y} \ast \hat{W})(f).
\end{equation}
\noindent where $\ast$ represents the convolution. In the standard 1D time series case, computing the spectral window consists of the Fourier transform of $W(t)$, which is usually done by replacing $y_\text{obs}(t)$ with an array of ones at each observation time stamp and then computing the periodogram. A spectral window peak present in $\hat{W}(f)$ convolved with a true signal in $\hat{y}(f_0)$ would then create copies at $\lvert f_0 \pm f\rvert$, which we refer to as aliases.

In the astrometric case, the time series contains 2D information of the orbit and a dependence on the scanning angle $\psi$. Using the notation from equation 10 from \cite{holl2023} for the AL measurements $w$, we assume that the data consists of a single-source model $w_\mathrm{ss}$ and a Keplerian companion $w_\mathrm{k1}$,

\begin{equation}
\begin{split}
w^\mathrm{(model)} &= w_\mathrm{ss} + w_\mathrm{k1} \\
w^\mathrm{(model)} &= (\Delta\alpha^\star_0 + \mu_{\alpha^\star} t)\sin\psi + (\Delta\delta_0 + \mu_\delta t)\cos\psi \\
& + \varpi f_\varpi + (BX + GY)\sin\psi \\
& + (AX + FY)\cos\psi .
\end{split}\label{eq:wmodel}
\end{equation}
where $\Delta\alpha^\star_0$ and $\Delta\delta_0$ are the position offsets, $\mu_{\alpha^\star}$ and $\mu_\delta$ are the proper motions, $\varpi$ is the parallax, $f_\varpi$ is the along-scan parallax factor (five single-star parameters), A, B, F, G are the Thiele-Innes coefficients and X and Y the elliptical rectangular coordinates. Grouping the terms along RA and Dec gives

\begin{align}
    \Delta\alpha(t) = \Delta\alpha^\star_0 + \mu_{\alpha^\star}t + BX + GY &\\
    \Delta\delta(t) = \Delta\delta_0 + \mu_\delta t + AX + FY ,
\end{align}
which simplifies the along-scan equation to

\begin{equation}
w = \Delta\alpha(t)\sin\psi + \Delta\delta(t)\cos\psi + \varpi f_\varpi.
\end{equation}

We ignore the $\varpi f_\varpi$ terms and focus solely on the dependence of $\psi$ for the purpose of the astrometric spectral window (with the aim of understanding the RA and Dec components individually). Following the same principle as in Equation \ref{eq:y_obs}, the observed $w_\text{obs}$ will depend on Gaia's scan-law window function $W_\text{Gaia}(t)$ and taking its Fourier transform

\begin{equation}
w_\text{obs} =  W_\text{Gaia}(t)\left[\Delta\alpha(t)\sin\psi + \Delta\delta(t)\cos\psi\right],
\end{equation}

\begin{equation}\label{eq:ft_w}
\begin{split}
\hat{w}(f) = \lbrace \hat{W}_\text{Gaia} \ast \Delta\hat{\alpha} \ast \mathcal{F}\lbrace \sin\psi\rbrace \rbrace(f) \\
+ \lbrace \hat{W}_\text{Gaia} \ast \Delta\hat{\delta} \ast \mathcal{F}\lbrace \cos\psi\rbrace \rbrace(f).
\end{split}
\end{equation}
In the case of the AL time series, the Fourier transform not only depends on the observing time stamps given by $W_\text{Gaia}(t)$, it now has an extra dependence on the transforms of the $\sin \psi$ and $\cos \psi$, which also vary over time. The scanning-law terms will tend to have a signal at frequency $f_{m,n}$ and its convolution with a real astrometric period $P$ would then generate artifact peaks $\lvert 1/P \pm f_{m,n}\rvert$. 

In order to determine the shape of the convolution between $\hat{W}_\text{Gaia}$ and the respective component for RA and Dec, we compute each term on the right hand side of Equation \ref{eq:ft_w} individually by setting $\Delta\alpha=1$ and $\Delta\delta=0$, and vice versa. We obtain the estimate of the spectral window for each component per sky direction,

\begin{align}
\mathcal{S}_\alpha= \hat{W}_\text{Gaia} \ast \mathcal{F}\lbrace \sin\psi \rbrace\\ 
 \mathcal{S}_\delta=  \hat{W}_\text{Gaia} \ast \mathcal{F}\lbrace \cos\psi \rbrace,
\end{align}
which captures the artifacts caused by the unevenly spaced cadence, along with those from the varying scanning angles.

When computing the spectral window using the astrometric periodogram, 
the procedure consists of probing each component independently. This means passing as the data $w_\alpha = \sin \psi$ and $w_\delta = \cos \psi$, which is the zero-frequency limit of the trial orbit. We avoid removing the single-star model when computing the periodogram, since subtracting this component would yield a zero power periodogram\footnote{The equivalent to the standard Lomb-Scargle periodogram would be to avoid subtracting the mean of the data before computing the spectral window, otherwise all values would be 0 and the result would be null.}. After computing the probes for the $\alpha$ and $\delta$ components, the periodogram window is defined by combining their $\chi^2$ reductions

\begin{equation}
    \mathcal{W}(f) = \frac{\Delta \chi^2_\alpha (f) + \Delta \chi^2_\delta (f)}{ \chi^2_{0,\alpha}  +  \chi^2_{0,\delta}}
    \label{eq:spec_window_astro}
\end{equation}
\noindent where $\chi^2_{0,\alpha}$ and $\chi^2_{0,\delta}$ are $\chi^2$ of the base model for the $\sin \psi$ and $\cos \psi$ terms respectively. However, since there is no base model because we are not computing the single-star model, each term in the denominator are the weights given by $\chi^2_{0,\alpha} = \sum_i \sin ^2 \psi_i/ \sigma_i^2$ and $\chi^2_{0,\delta} = \sum_i \cos ^2 \psi_i/ \sigma_i^2$. We can interpret the value of $\mathcal{W}(f)$ as the degree to which an orbit at frequency $f$ resembles a constant sky offset, which means that the single-star fit would absorb some of the companion's orbit as a position bias.

The shape of $\mathcal{W}(f)$ resembles the one from the spectral window of a typical time series. It consists of a main lobe centered at zero-frequency along with several sidelobes at frequencies caused by the sampling, which tend to align with the frequencies from $f_{m,n}$ (see Sect. \ref{sub:spec_healpix}). For our purposes, we define a sidelobe as any local maximum of $\mathcal{W}(f)$ at frequencies outside the main lobe centered at $f=0$, whose width is $\sim 1/T$. We classify sidelobes by their height $\mathcal{W}(f_s)$, with the main lobe always being the highest one at $\mathcal{W}(0)=1$, and denote sidelobes with $\mathcal{W}(f_s) \ge 0.5$ as significant. We require that independent sidelobes be separated by at least one Rayleigh resolution $\mathfrak{R}=1/T$, since some scanning-law frequencies $f_{m,n}$ lie $\approx\mathfrak{R}$ apart, but note that this separation is not sufficient to resolve two independent signals \citep[see][for a discussion of the Rayleigh criterion]{RamirezDelgado2025}.

In order to maintain a consistent notation throughout the manuscript, we define the following terms. A \emph{scanning-law frequency} $f_{m,n}$ comes from equation~\ref{eq:holl3} \citep{Holl2023scanlaw}. A \emph{sidelobe} $f_s$ is a local maximum of the spectral window $\mathcal{W}(f)$, where sidelobes usually lie at some $f_{m,n}$. An \emph{alias} is a periodogram peak at $|f_0 \pm f_s|$, produced by a true signal at $f_0$ through a sidelobe of the spectral window. When the height of the alias peak exceeds the true peak, the periodogram returns a \emph{wrong period}, meaning there is a real signal but its recovered period is incorrect. We reserve \emph{spurious signal} for the case studied by \cite{Holl2023scanlaw}, a periodic signal at $f_{m,n}$ itself that is present in the data without any companion.

\begin{figure*}
    \centering
    \includegraphics[width=0.7\linewidth]{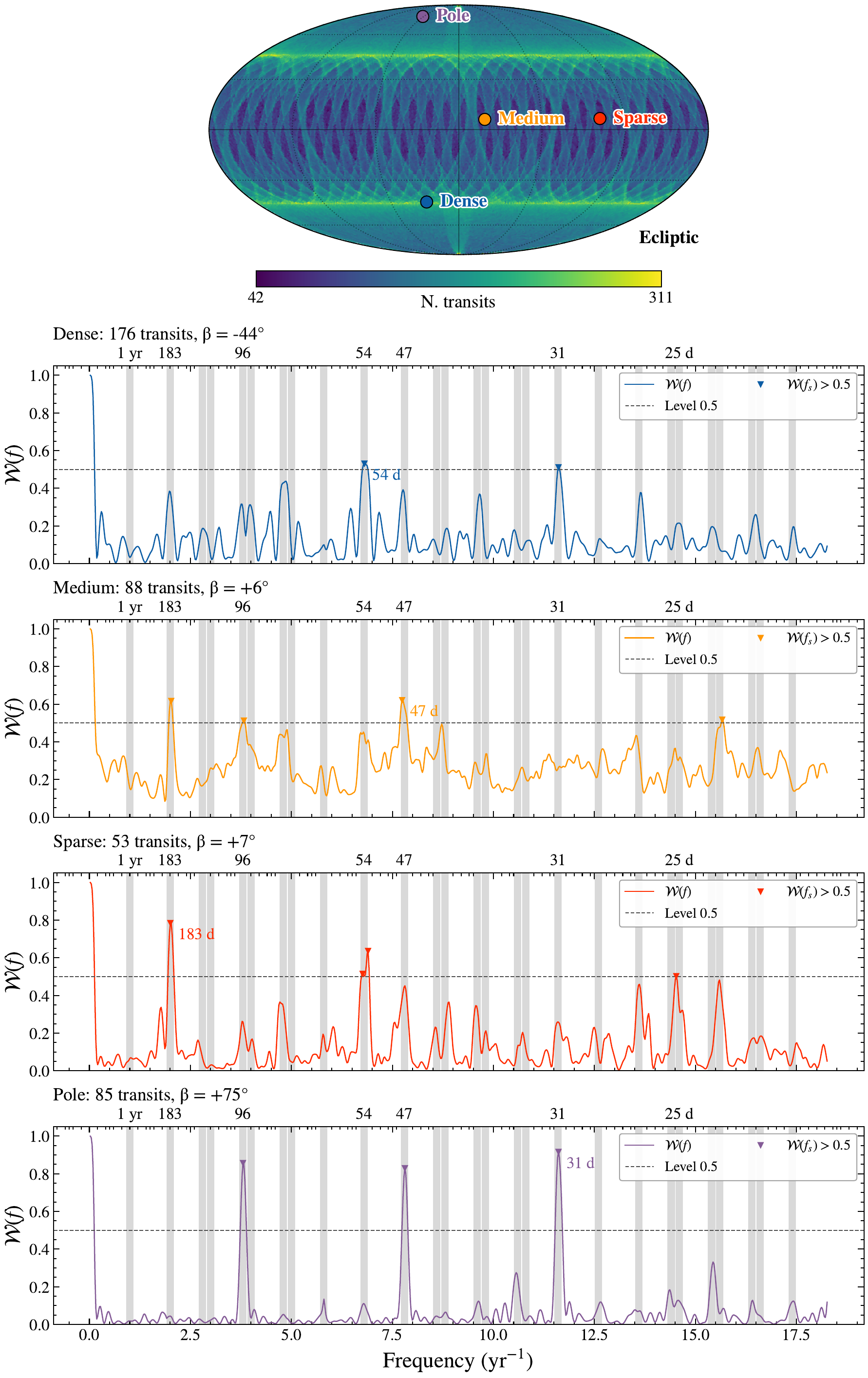}
    \caption{\textbf{Top:} Skymap color-coded based on the number of GOST transits per pixel, with four locations marked with colored dots to illustrate the spectral window. \textbf{Bottom panels:} Example of astrometric spectral windows computed based on Equation \ref{eq:spec_window_astro} for the four different sky positions shown above (colors match the circles above). The four positions illustrate how the scanning-law frequencies in the spectral window vary as a function of position. The dense panel shows for a region close to $\beta=-44^\circ$ with 176 data points, the two middle panels areas near the ecliptic plane with 88 and 53 transits respectively, and the bottom panel for a location near the ecliptic pole with 85 transits. We highlight the values of $f_{m,n}$ in the gray vertical bands, and the sidelobes that reach a value greater than 0.5 (dashed horizontal line) with triangles.}
    \label{fig:gaiaspec_example}
\end{figure*}

\section{Spectral Windows Across the Sky}\label{sub:spec_healpix}

We used the Gaia Observations Forecast Tool (GOST)\footnote{\url{https://gaia.esac.esa.int/gost/index.jsp}} to generate the astrometric time series for a given sky position. We applied the same procedure as \cite{Yahalomi2026} and \cite{El-Badry2024} to generate a level 6 HEALPix grid in equatorial coordinates, with 49,152 pixels at $\approx0.92^\circ$ separation, which serves as a good approximation to \textit{Gaia}'s across-scan field of view of $\approx0.70^\circ$.

We query the complete DR4 baseline (July 25, 2014 to January 20, 2020; \citealp[]{Hernandez2026}) and keep every predicted transit, including the ecliptic-pole scanning phase at the beginning of the mission. This is the same sampling as in the \epo\ catalog (Sect.~\ref{sub:epochalypse}). However, we note that the nominal starting date for the DR4 astrometry corresponds to October 11, 2014 \citep{Hernandez2026}, which means that any published epoch astrometry will begin after this point and omit data taken during the special ecliptic pole scanning law. Additionally, we did not account for any non-usable transits flagged by the Astrometric Global Iterative Solution \citep[AGIS,][]{Lindegren2012}. The total yield is then 4.64 million transits over all positions, with 42 to 311 per sky position, and with a time baseline of $T=2005$ days.

\begin{figure}
    \centering
    \includegraphics[width=1\linewidth]{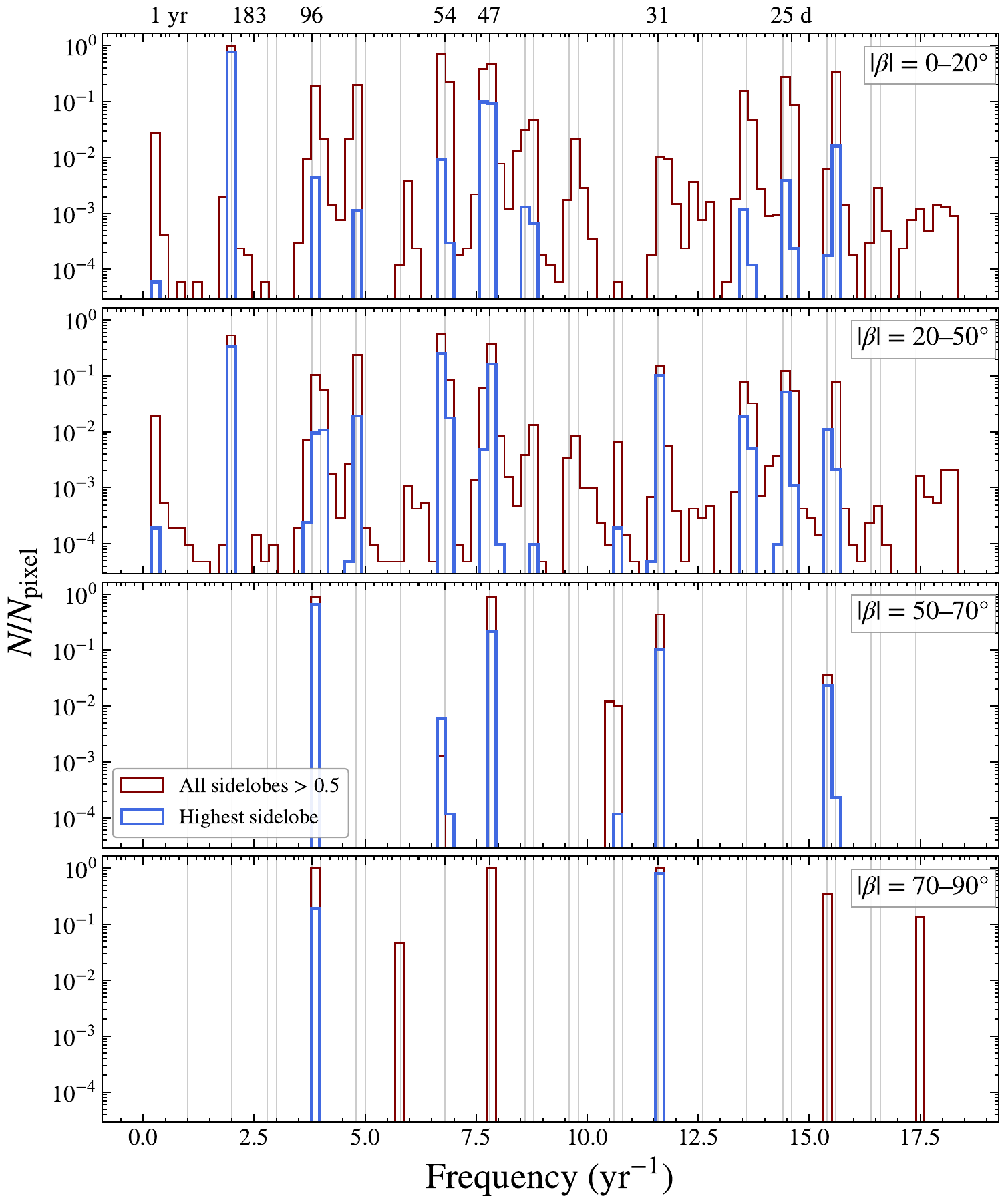}
    \caption{Distribution of the recovered spectral window artifacts at each $\beta$ latitude in the \textit{Gaia} HEALPix grid, with $|\beta|= 0-20^\circ$ (top), $20-50^\circ$ (2nd panel), $50-70^\circ$ (3rd panel) and $70-90^\circ$ (bottom panel). The blue histograms show the distribution of frequencies of just the highest sidelobe peak from the spectral window computed for each individual time series at each pixel, while the maroon histograms show the distribution of the frequencies of the sidelobes that go above a power of 0.50. The frequencies associated with the scanning-law from Equation \ref{eq:holl3} are shown as gray vertical lines and labeled at the top. Each histogram is normalized by $N_\text{pix}$, the number of pixels in each band.}
    \label{fig:period_distr}
\end{figure}

To highlight how the position of the sky determines the expected spectral window artifacts (and in turn the expected wrong periods), we compute the spectral window for each pixel in our HEALPix grid. Figure \ref{fig:gaiaspec_example} shows the spectral window from the astrometric periodogram computed following Equation \ref{eq:spec_window_astro} for four different pixels. The locations were picked based on the sampling at each position, with ``dense", ``medium", ``sparse" and``pole'' referring to each position based on the number of transits and location. The dense case lies at an ecliptic latitude of $\beta=-44^\circ$, with a significant number of transits (176 transits), while the medium and sparse are picked near the ecliptic to show cases with lower sampling (88 transits and 53 transits, respectively). The fourth location lies near the ecliptic pole at $\beta = +75^\circ$, where the scanning-law has a different pattern than in the other cases. The four spectral windows of Figure \ref{fig:gaiaspec_example} show that the sky position determines the sidelobes with the highest power in $\mathcal{W}(f)$. For the dense case, the main sidelobe lies at a period of 54 days, while for the two near the ecliptic plane cases, the medium case is dominated by the frequencies at 47 days and half-year ($\sim$ 183 days) and mostly the half-year frequency for the sparse case. Lastly, the pole case has three high peaks in $\mathcal{W}(f)$ at 31, 47 and 96 days. The scanning-law periods from \cite{Holl2023scanlaw} are highlighted in the gray shaded bands, showing that all of these significant peaks match the values found in their study.

Since the spectral window will have different patterns and dominant sidelobes depending on the position of a source \citep[see Appendix C plots in][]{Holl2023scanlaw}, knowing the frequencies of these sidelobes beforehand will help flag wrong period detections. To understand how these artifacts vary according to $\beta$, we calculated the astrometric spectral window for each pixel on the HEALPix grid and separated them into four different ranges of $\beta$. Figure \ref{fig:period_distr} shows the distribution of the highest sidelobe peak (blue) and the distribution of sidelobes that go above a height of $50\%$ of the main lobe (maroon). For sources close to the ecliptic plane (top two panels), we find that the periodogram would be affected by a wide range of sidelobes at the scanning-law frequencies (gray vertical lines). Some of the most recurring ones are associated with half-year, 91, 96, 54, 47 days, while the rest also match the expected values from Equation \ref{eq:holl3}. However, for latitudes close to the ecliptic pole (bottom two panels), only a handful of artifacts appear, where 96, 47 and 31 days are the most common periods of the sidelobes. This is likely attributed to the precession terms $m\ge 1$ dominating near the poles, while near the ecliptic the yearly terms are the most dominant.

We will show in Sect. \ref{sub:epochalypse} how our predicted scanning-law artifacts trace the positions of the wrong periods found in the mock catalog of \epo. Therefore, it is important for planet searches to be aware of these effects when analyzing the DR4 time series. Once a candidate planet is tentatively found, a step of the analysis should consist of checking whether the recovered period lies close to any of these artifacts based on the source's position on the sky.

\begin{figure*}[t]
    \centering
    \includegraphics[width=1\linewidth]{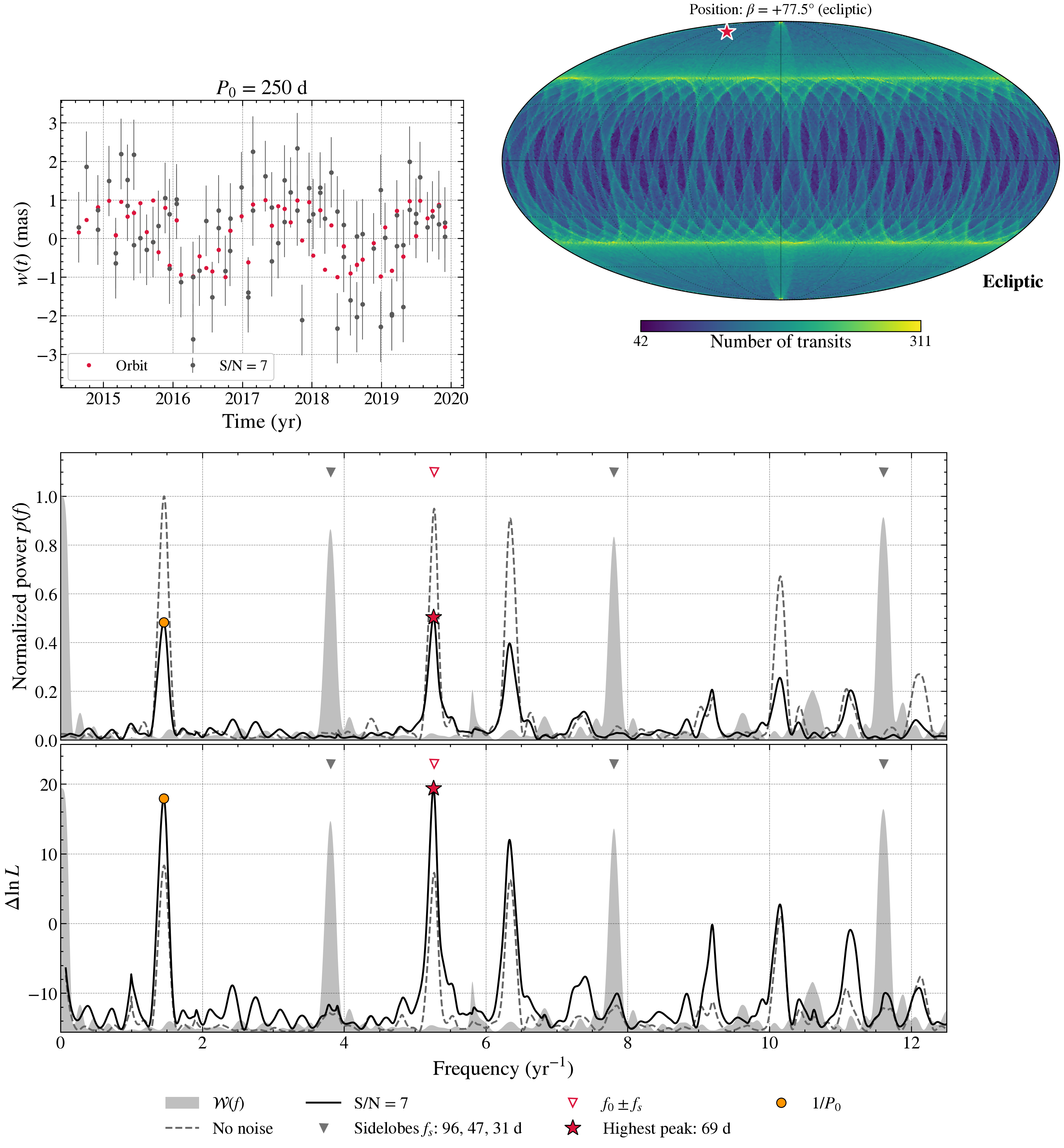}
    \caption{Demonstration of the effect of alias artifacts caused by the spectral window artifacts on the periodogram of a synthetic astrometric time series. \textbf{Top left:} astrometric time series of a companion with an orbital period of 250 days computed from Equation \ref{eq:synthetic_astro}, with the true orbit in red and the orbit plus white noise with S/N$=7$ in gray. \textbf{Top right:} Gaia HEALPix grid color coded based on the number of transits from GOST, and highlighting the position from which the time series on the top left panel is computed with a red star. \textbf{Middle:} $\mathcal{W}(f)$ (gray shaded region) and astrometric periodograms for the noiseless (dashed line) and noisy (solid black line) time series. The period of the companion is shown by the orange circle, while the spectral window peaks are highlighted by gray triangles, and the wrong recovered period (highest peak) by a red star. \textbf{Bottom:} same as the middle panel but using the marginal likelihood periodogram.}
    \label{fig:demo_convolution}
\end{figure*}

\subsection{Wrong Periods Caused by Window Artifacts}\label{sub:false_detect}

The spectral window artifacts will pose a problem not only at frequencies predicted by Equation \ref{eq:holl3}. As mentioned in Sect.~\ref{sub:spec_window}, the modulated frequencies of the scanning-law convolved with a real signal will produce artifact peaks at their differences. If we consider a companion with an orbital frequency of $f_0=1/P_0$, interacting with the frequency of a sidelobe $f_s$ as the ones found in the previous section, we expect that the periodogram will exhibit peaks at combinations of $|f_0\pm f_s|$. 

We demonstrate this issue in the context of searching for companions in the AL time series. We used the \textit{Gaia} DR4 observation time stamps predicted using GOST from Sect.~\ref{sub:spec_healpix} to generate a synthetic time series for a target located close to the ecliptic pole with a companion in a face-on, circular orbit with a 1 mas amplitude. The values of $w$ are given by
\begin{equation}
\begin{split}
    w_i= \cos(2\pi f_0 t_i) \sin(\psi_i) + \\
    \sin(2\pi f_0 t_i) \cos (\psi_i) + \sigma~\mathcal{N}(0,1)
\end{split}\label{eq:synthetic_astro}
\end{equation}
where $\sigma= \sqrt{\sum_i w_i^2}/(S/N)$, $w_i$ is the noiseless signal, $\mathcal{N}(0,1)$ is white noise and $P_0=250$ days. 

The top left panel of Figure \ref{fig:demo_convolution} shows the time series for the true orbit traced in the respective DR4 observation times (red), while gray shows a case where the $S/N=7$ along with their error bars. The top right panel illustrates the location of the pixel from which we simulate the time series (red star) color coded with the number of transits per pixel as a reference. The middle panel of Figure \ref{fig:demo_convolution} shows the spectral window $\mathcal{W}(f)$, and the periodogram for the true and noisy orbits computed with the astrometric periodogram. The sidelobes of the spectral window are at periods of 31.5, 46.8 and 96 days, as expected for sources near the ecliptic poles (see Figure \ref{fig:period_distr}). For the case of the noiseless time series, the periodogram (dashed line) recovers the correct period as the highest power peak, with the second highest peak landing at $f_0 + f_s= 1/69$~days$^{-1}$. Once we add the white noise into the time series, the artifact peak becomes the highest power frequency in the periodogram resulting in a wrong period detection. The interaction of the true periodicity with the sidelobe at 96 days is sufficient to mislead the algorithm into selecting the alias as the orbital period. The marginal likelihood periodogram (bottom panel of Figure~\ref{fig:demo_convolution}) shows a similar picture, where in the noiseless case the true period is the highest peak, while for the noisy one the alias at 69 days becomes the highest peak. This demonstrates that at moderate S/N, the sidelobes of the \textit{Gaia} spectral window can push a wrong peak at $f_0 \pm f_s$ to higher power than the true orbital frequency, producing a wrong period detection unless candidate periods are vetted against the source's spectral window.

\section{Wrong Astrometric Periods in Mock \textit{Gaia} DR4 Time Series}\label{sec:sec3}

Following the analysis of the spectral windows presented in the previous section, we explore situations where alias periods could be an issue in DR4. We utilize the \epo\ catalog from \cite{Yahalomi2026} to determine whether the wrong periods found in their study are caused by spectral window artifacts. We focus on a handful of these cases to understand what are some of the causes that might lead a periodogram to recover the incorrect period and to provide recommendations for future \textit{Gaia} DR4 searches. 

\subsection{False-detections in mock \textit{Gaia} Catalogs}\label{sub:epochalypse}

\cite{Yahalomi2026} found that in both the \epo\ and LW26 mock \textit{Gaia} DR4 catalogs there is a subset of incorrectly recovered periods. Although some of these periods are associated with injected periods above the DR4 time baseline, there is a notable fraction of wrong periods where the recovered period $P_\text{rec}$ is $P_\text{rec} < P_\text{inj}/2$ (3098 systems, 6\% of the \epo\ sample and 628 systems, 2.9\%, in LW26). \cite{Yahalomi2026} confirmed that a fraction of these wrong periods lie close to the predicted scanning-law artifacts from \cite{Holl2023scanlaw}. Although the \epo\ and LW26 use different procedures to characterize the orbits of the companions (periodograms and MCMC orbit modeling, respectively), \emph{both are sensitive to these sources of false-positive detections}. 

We explore in depth the population of wrong periods from both catalogs to determine whether they match with our predicted spectral window artifacts. We built our own selection of wrong period systems identified from \epo\ and LW26 by choosing systems with significant detections and injected periods shorter than the time baseline $5.5$~years. A recovered period is incorrect if it differs by more than a factor of 1.2 of the injected period \citep[same condition used in][]{Yahalomi2026}. This results in 9507 wrong periods in \epo\ and 3886 in LW26. However, most of these wrong periods are unrelated to spectral window aliases, with the majority (65\% in \epo\ and 96\% in LW26) associated with an injected period close to the time baseline, and another 23\% of the \epo\ wrong periods spread uniformly in $\log P_\text{rec}$ below 20 days. Therefore, we restrict our analysis to $P_\text{inj}<T/2$ and $20\,\text{days} \le P_\text{rec} \le T$. Additionally, we omit recovered periods at $2P_\text{inj}$, $P_\text{inj}/2$ and $P_\text{inj}/3$ since these are caused by harmonics of the injected period and not by the artifacts of the spectral window. This leaves 1078 systems in \epo\ and 118 in LW26, which corresponds to 11\% and 3\% of each sample, respectively. 

\begin{figure*}
    \centering
    \includegraphics[width=0.85\linewidth]{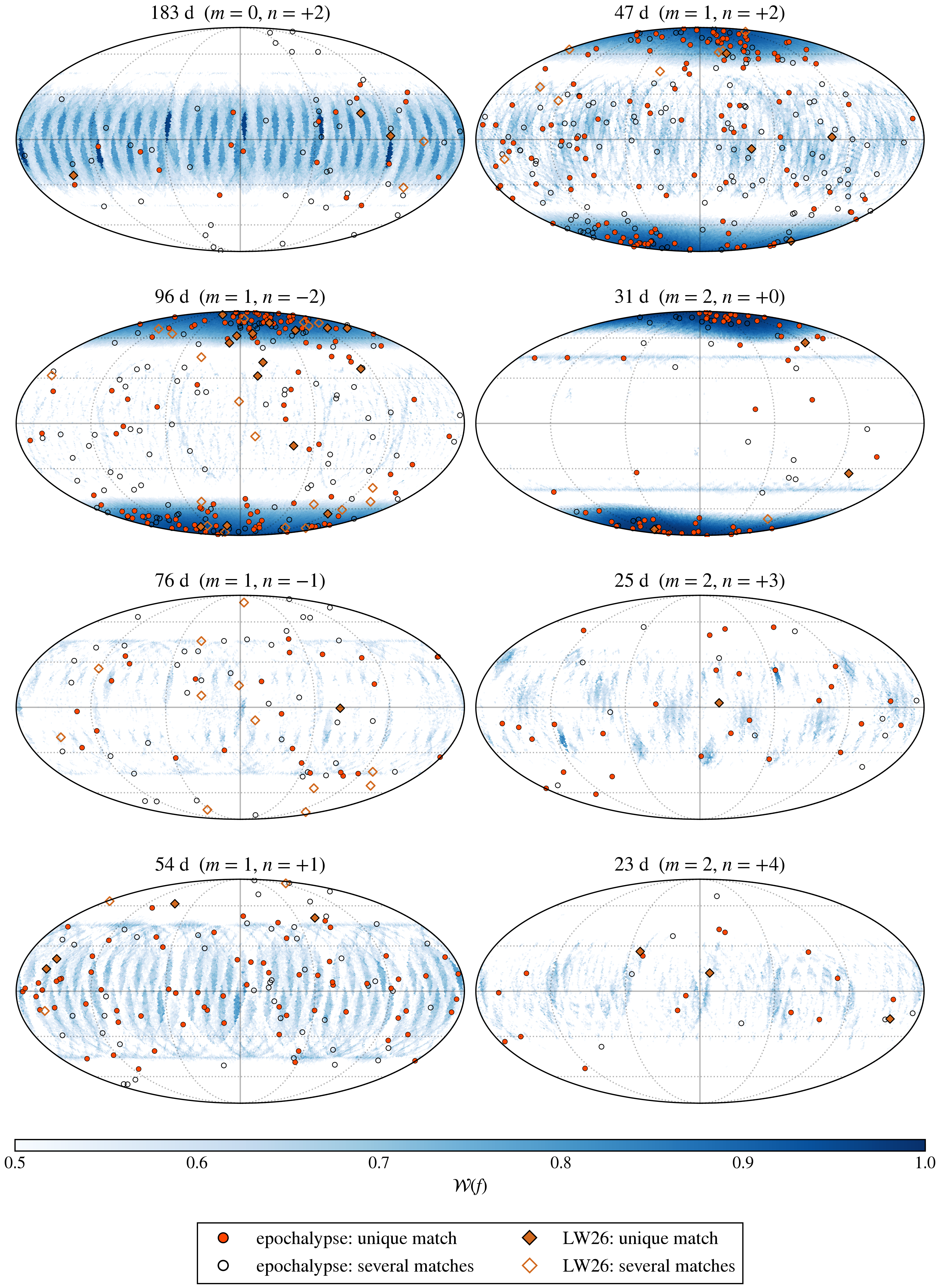}
    \caption{All-sky maps in ecliptic coordinates shown on the HEALPix grid and color coded according to the power of the spectral window sidelobe associated with a scanning-law frequency $f_{m,n}$, computed from the GOST transits of each pixel. Each panel shows a different $f_{m,n}$, and their $(m,n)$ from Equation \ref{eq:holl3}. The circular dots represent the locations of wrong periods from \epo\ and the diamond ones from the LW26 catalog which satisfy the criterion from Equation \ref{eq:alias_criterion}. Filled symbols are attributed to systems that match a single frequency, while open symbols show those that match several. They are plotted in the panel associated with their respective $f_{m,n}$ alias that caused the wrong period detection.}
    \label{fig:catalogs_spirous}
\end{figure*}

As shown in Sect. \ref{sub:false_detect}, a sidelobe at frequency $f$ moves the power of a companion at $f_0$ to $|f_0 \pm f|$. To determine whether a recovered period arises from a spectral window artifact, we define the criterion
\begin{equation}\label{eq:alias_criterion}
    \left|\frac{1}{P_\text{rec}} - \left|\frac{1}{P_\text{inj}} \pm f\right|\right| \leq \frac{1}{2T},
\end{equation}
where $T = 2005$\,days is the baseline of our GOST time series (Sect.~\ref{sub:spec_healpix}), such that $1/(2T)$ is half the width of a periodogram peak. We apply Equation \ref{eq:alias_criterion} to check $f$ against: (i) scanning-law aliases where $f= f_{m,n}$ from Equation \ref{eq:holl3}, and (ii) own-window aliases where $f=f_{s,k}$ are the main three sidelobes $k=1,2,3$ from $\mathcal{W}(f)$ associated with the HEALPix position of the source. A condition such as $|1/P_\text{rec}- f|\leq 1/(2T)$ cannot capture the type of aliases caused by the convolution of the spectral window and a true signal, as shown in Sect. \ref{sub:false_detect}. 

For the \epo\ sample, we find that 892 of the 1078 wrong periods (83\%) match scanning-law aliases, and 553 (51\%) match aliases of the three highest sidelobes of their own spectral window. For the LW26 case, the corresponding numbers are 82 of 118 (69\%) and 44 (37\%). We note that both types of aliases overlap in nearly all systems because the sidelobe frequencies almost always align with $f_{m,n}$. Figure \ref{fig:catalogs_spirous} maps the recovered values of $f_{m,n}$ in individual HEALPix maps, with each panel corresponding to a single frequency $f_{m,n}$. The color gradient in the background represents the height of the respective $f_s$ sidelobe in the spectral window at each pixel, shown where it exceeds a value of 0.5. We superimpose the positions of the \epo\ (dots) and LW26 (diamonds) systems that satisfy Equation \ref{eq:alias_criterion} according to their respective value of $f_{m,n}$. Filled symbols represent systems that match a single frequency (579 in \epo\ and 51 in LW26), while open symbols show those that match several (313 and 31, respectively), which appear in more than one panel. Of these, 124 \epo\ and 16 LW26 systems match none of the eight frequencies shown and are not shown in the figure.

The figure illustrates that the locations of the systems with recovered periods affected by the scanning-law artifacts tend to match the location in the sky of the most significant sidelobe. For 63\% of the \epo\ systems, the matched sidelobe exceeds 0.5 at the position of the source. The $1/f_{m,n}=\;$96, 47, and 31 days panels clearly show this agreement based on the large density of detections found near the ecliptic poles, where these frequencies have large values of $\mathcal{W}(f)$. Meanwhile, towards weaker and less common sidelobes, such as those at 25 and 23\,d, the points appear randomly scattered. 

Ultimately, while we can know the main spectral window artifacts in advance when conducting our planet search algorithms, these will not be able to explain all of the wrong periods (e.g., missing periods in Figure \ref{fig:catalogs_spirous}). For the \epo\ sample, we found that 186 of the 1078 wrong periods within our period selection did not match any of the scanning-law frequencies. These 186 systems are the weakest detections in our sample, with a median false-alarm probability (FAP) of 0.02 compared to $10^{-4}$ for the rest of the sample. They also tend to lie near the ecliptic plane with 84\% of these systems found at $|\beta|<45^\circ$, where the spectral window has wide range of moderate sidelobes rather than a few dominant ones (see Figure \ref{fig:period_distr}). At high S/N, most of these unmatched systems have mostly eccentric orbits ($e\ge0.5$), which causes the peaks at the harmonics of the injected period from the orbital harmonics to dominate over the alias frequency. For the case of real DR4 astrometry, we do not know the frequencies, number of companions, and eccentricities a priori, which means that careful vetting of candidate companions should be an important step of the analysis. Computing the spectral window of each time series, flagging its most significant sidelobes, and checking the source position against the sky maps shown here provides a simple way to scrutinize planet candidate detections.
 

\begin{figure*}
    \centering
    \includegraphics[width=1\linewidth]{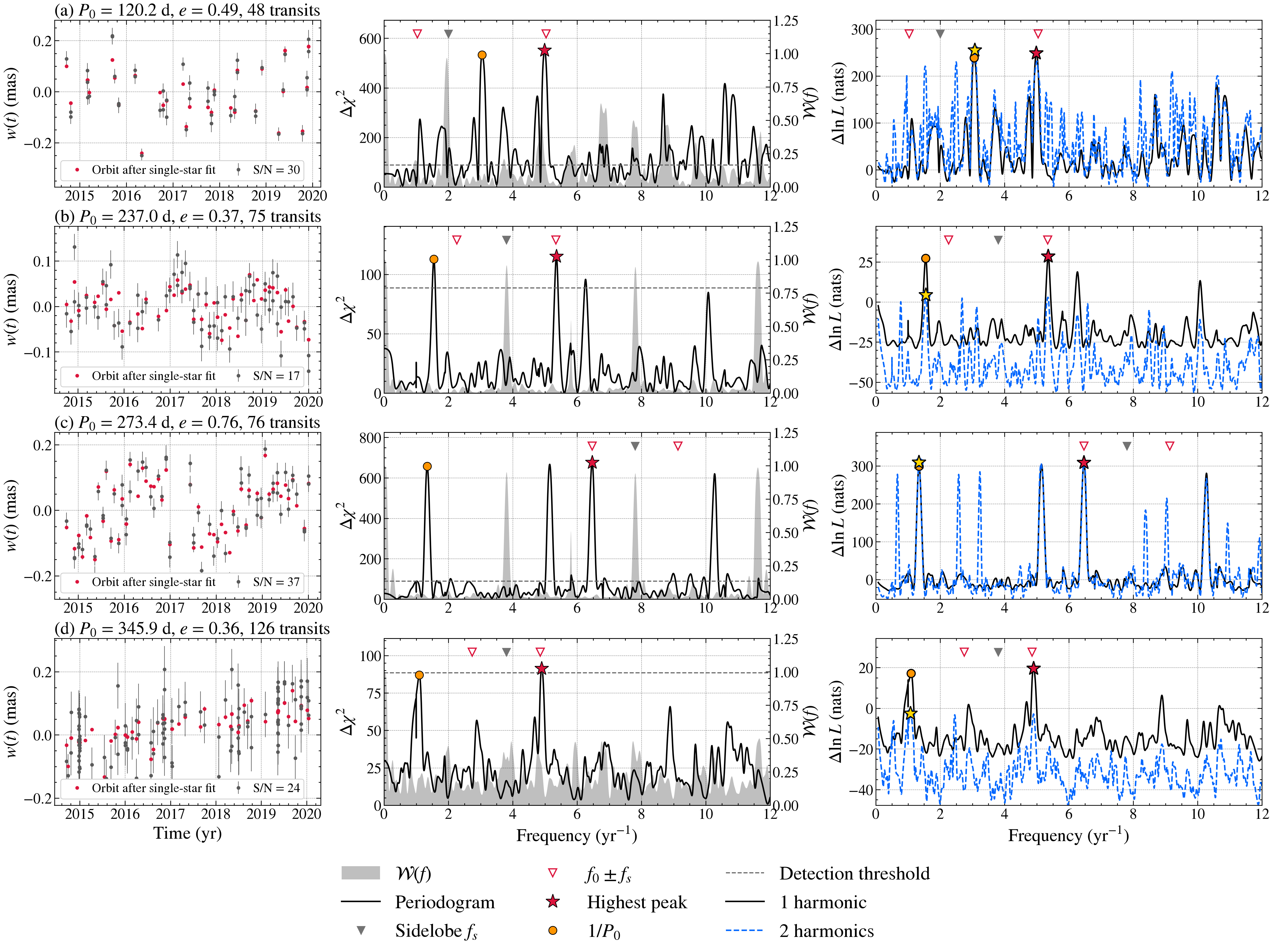}
    \caption{Selected four \epo\ cases with wrong recovered periods. \textbf{Left column:} AL time series after removing the single-star component with its reported uncertainties (gray) and the injected companion contribution left after the single-star fit (red dots). Its orbital parameters and number of data points are shown in the title of each panel. \textbf{Middle column:} astrometric periodogram, shown as the $\chi^2$ reduction $\Delta\chi^2(f)$ (black solid line) and $\mathcal{W}(f)$ (gray shaded region) for each corresponding case with the injected period marked by the orange circle and the recovered period by a red star. The spectral window sidelobes are marked as done in Figure \ref{fig:demo_convolution}. The horizontal dashed line shows the detection threshold set by \cite{Yahalomi2026} for the \epo\ catalog, computed by setting a 1\% false positive rate in the control population. \textbf{Right column:} marginal likelihood periodograms of the same time series for one (black line) and two (blue dashed line) harmonics. The highest peak of each curve is marked by a star with red for one harmonic and gold for two harmonics.} 
    \label{fig:individual_cases}
\end{figure*}

\subsection{Individual \epo\ Systems with Wrong Periods}\label{sub:individual}

We analyze a few individual systems from the 892 wrong periods in \epo\ from Sect. \ref{sub:epochalypse} to determine why $P_\text{rec}$ matches an alias at $f_{m,n}$ and to verify our selection criterion. Each system matches a single frequency $f_{m,n}$, while the second-highest peak of its periodogram lies at the injected period (this occurs in 610 of the 892 aliases). We picked four systems, where in three of them the sidelobe of the spectral window reached a value of $\mathcal{W}(f_s)>0.95$ for periods of 183, 96 and 47 days, while the fourth one is a case where $\mathcal{W}(f_s)<0.5$ but still resulted in a recovered period at a window alias. We recomputed the astrometric periodogram and the marginal likelihood periodogram for all of these systems and found the highest peak to match the recorded peak in \epo.

Figure \ref{fig:individual_cases} shows the time series and the resulting periodogram and spectral window for each of these cases. The injected orbital period, eccentricity, S/N, and number of transits for each target are displayed in the time series panel on the left column of Figure \ref{fig:individual_cases}\footnote{We note that the S/N shown in the figure is the catalog value of \cite{Yahalomi2026}, which is defined for the total number of epochs predicted by GOST and suppresses the signal-to-noise ratio of long-period orbits with an effective detectability metric that they show scales with acceleration at long periods. This S/N is generally larger than the S/N defined in Sect.~\ref{sub:false_detect}, which is simply defined as the ratio between the norm of the noiseless signal and the per-epoch noise, without any long-period suppression.}. As in Figure \ref{fig:demo_convolution}, we highlight the aliases caused by the $f_0 \pm f_s$ in the periodogram. The top three cases exhibit the same behavior as the experiment in Sect. \ref{sub:false_detect}, where the most significant peak is attributed to an artifact caused by the convolution of a true companion with the main sidelobe of $\mathcal{W}(f)$. In all four panels the second-highest peak matches the injected period, which occurs in 68\% of the scanning-law aliases from Sect. \ref{sub:epochalypse}. Therefore, the true signal is usually detected but it is overshadowed by its own alias. For the case shown in panel (c), two other high peaks lie at the aliases caused by the 96 and 31.5 days sidelobes (with periods of 71 and 35 days respectively). This demonstrates that wrong periods could arise not only from a single $f_{m,n}$ but also from multiple combinations with a real signal. 

The right column of Figure~\ref{fig:individual_cases} shows the marginal likelihood periodograms of the same time series. With one harmonic, the marginal periodogram selects the same alias as the astrometric periodogram in all four systems. However, with two harmonics the true period becomes the highest peak in all four systems, since the second harmonic absorbs part of the effect the eccentricity contributes in the signal. The alias peak remains the second-highest peak in all four cases, which means that this procedure is not able to fully remove its contribution in the periodogram. In panels (b) and (d), the two-harmonic $\Delta\ln L$ is close to or below zero, since the prior amplitude ($\sigma_\mathrm{amp}=10$\,mas) is much larger than the signals ($\sim 0.1$\,mas).

\begin{figure*}
    \centering
    \includegraphics[width=0.8\linewidth]{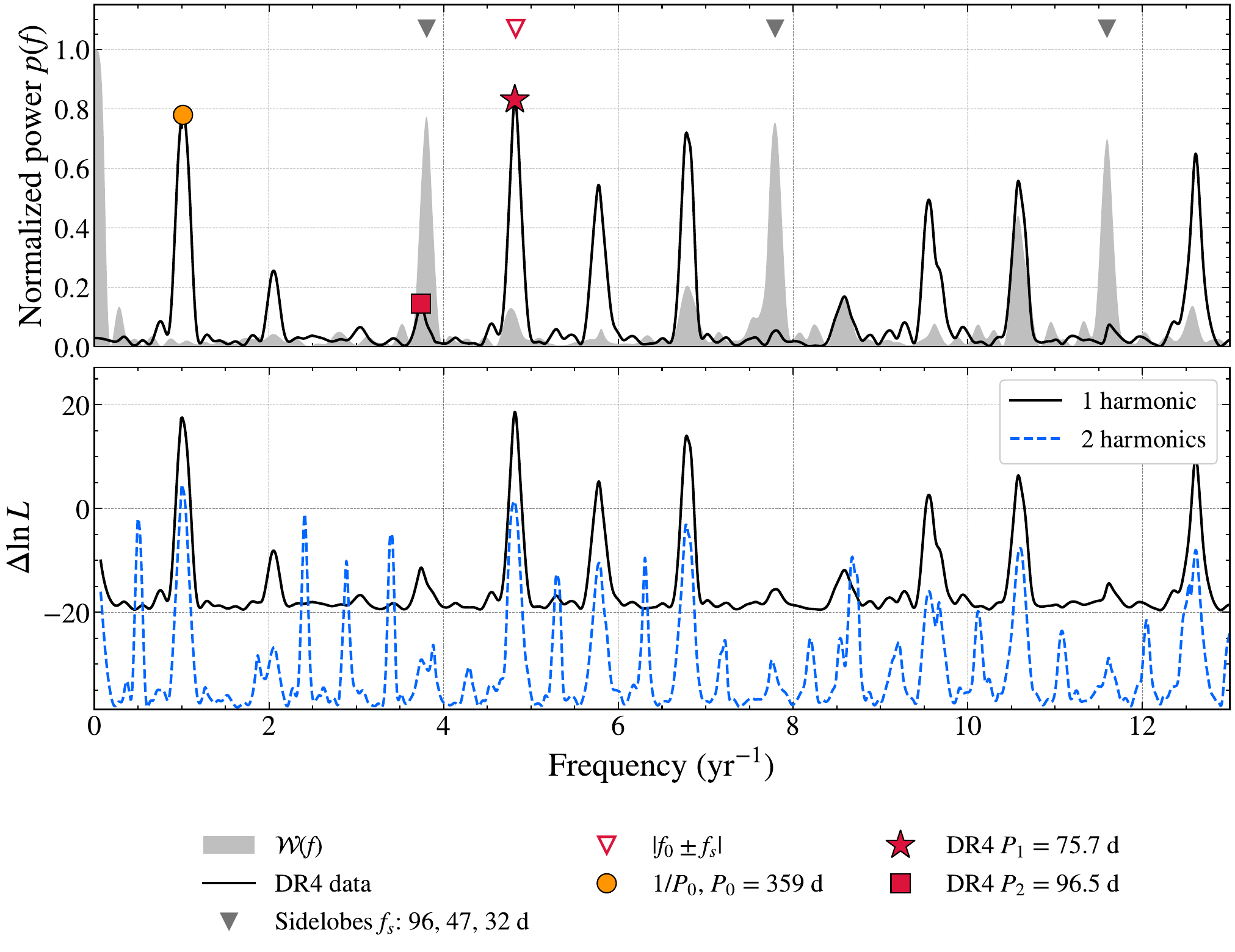}
    \caption{\textbf{Top:} astrometric periodogram of the DR4 epoch astrometry, and $\mathcal{W}(f)$ of the star's own transits (gray shaded region). The true period from radial velocities \citep{Stefansson2025} is marked by the orange circle, while the two spurious periods quoted in \cite{Sozzetti2026} are marked with a box and a star. Gray triangles show the three highest sidelobes and the red triangle marks the alias found to be $f_0 + 1/(96\,\mathrm{d})$. \textbf{Bottom:} marginal likelihood periodograms ($\Delta \ln L$) of the same data with one (black solid line) and two (blue dashed line) harmonics per trial frequency.}
    \label{fig:gaia5b}
\end{figure*}

Panel (d) of Figure \ref{fig:individual_cases} is particularly interesting because the spectral window sidelobes do not have as high power as the previous three cases, yet the recovered period still matches a window alias artifact. With a value of $\mathcal{W}(f)=0.35$ at a period of 96 days, the recovered peak just barely passes the detection threshold while the true signal is just below it. This example illustrates that while the strongest sidelobes can usually be good predictors of alias peaks, in some cases where their power is not as significant there might still be a chance of finding  a detection that coincides with its aliases. 
    
\subsection{Gaia-5 DR4 Time Series}\label{sub:gaia5b}

Lastly, we show how the aliasing in the astrometric time series appears in a real \textit{Gaia} DR4 time series. We use Gaia-5\,b as an example where a period search pipeline picks up the wrong orbital periods. The system consists of a star with a brown dwarf companion with an eccentric orbit of $e =0.64$ and a period of $P = 358.6$ days, identified in \textit{Gaia} DR3 and confirmed with radial velocities \citep{Stefansson2025}. In the recently released DR4 planet candidate catalog, \cite{Sozzetti2026} reported that for Gaia-5\,b the results yielded an incorrect \texttt{OrbitalAlternativeMultiple} solution with periods of $P_1= 76$ days and $P_2 = 96$ days, instead of its true orbital period found through radial velocities. 

We analyze the Gaia-5\,b DR4 astrometric time series to determine whether these reported solutions are window aliases. We used the 834 CCD observations used by AGIS, combined them into 95 transits, and computed the astrometric periodogram including a single-star model. The top panel of Figure \ref{fig:gaia5b} shows the astrometric periodogram along with its respective $\mathcal{W}(f)$. We highlighted the frequencies of Gaia-5\,b's period, the spurious periods found in \cite{Sozzetti2026} and the highest spectral window sidelobes. The strongest periodogram peak matches the spurious period of $P_1= 76$ days in the \texttt{OrbitalAlternativeMultiple} solution, while $P_2 = 96$ days closely matches the highest spectral window sidelobe. Calculating the criterion from Equation \ref{eq:alias_criterion} reveals that the peak at 76 days agrees with the prediction of an alias caused by the combination of the companion's signal with the sidelobe at 96 days to within $0.01/T$. Therefore, both spurious DR4 periods are caused by the scanning-law frequencies, which is consistent with our expectation from Gaia-5's sky position at an ecliptic latitude of $\beta= +59.8^\circ$ (see Figure \ref{fig:period_distr}).

We repeat the procedure from Sect. \ref{sub:individual} and compute the marginal likelihood periodogram on the Gaia-5\,b astrometric time series. The bottom panel of Figure \ref{fig:gaia5b} shows the resulting periodograms for the one and two harmonics cases. Adding a second harmonic term reduces the power at the alias peak and recovers the true period of Gaia-5\,b as the most significant frequency (similarly to the cases explored with \epo\ in Sect. \ref{sub:individual}). We attribute this behavior to the companion's high eccentricity, meaning that some of its power leaks into higher order harmonics and the alias frequencies. Checking a higher order harmonic term can also serve as an important step in vetting the signal of a possible companion in the DR4 astrometric time series.

\section{Discussion \& Conclusions}\label{sec:conclusions}
This work presents some of the possible obstacles that planet searches in \textit{Gaia} DR4 must consider as sources of wrong period detections. Anticipating that any period search algorithm implemented for AL scan time series will be prone to aliases allows one to account for these issues. Ultimately, having a careful vetting procedure will mean that planet demographics studies will not be biased by these wrong periods.

While scanning-law signals may not bias us against the identification of an astrometric planetary signal in \textit{Gaia} data \citep[because a strong acceleration will most likely point to the presence of a companion;][]{Yahalomi2026}, we have shown that the period of the companion can still be wrong, even when its detection is real. As we have shown in the synthetic time series and in the \epo\ examples, the periodogram recovered the companion's true period, but its peak might be overshadowed by its alias. We showed that this issue is not only limited to small S/N, as some of the wrong periods recovered in \epo\ have high S/N.

We showed that the same issue we found in the mock catalogs is already present in the real DR4 data. For the Gaia-5\,b astrometry, the DR4 pipeline reported two orbital solutions that mismatch the true orbital period found with radial velocities. We explain the 76 day period orbital solution as an alias caused by the true period along with the 96-day sidelobe of the spectral window function (Sect.~\ref{sub:gaia5b}). Similarly to the \epo\ systems, when we included a second order harmonic term to the marginal likelihood periodogram, Gaia-5\,b's true orbital period becomes the most significant peak. 

Period searches in \textit{Gaia} astrometry should not rely on the highest periodogram peak alone. Using the spectral window to identify potential aliases and/or sampling the full Keplerian posterior (e.g. with the rejection sampler implemented in \texttt{harv}), keeping all posterior samples rather than a single period, will help identify wrong periods of candidate companions. A simple procedure to implement the spectral window check could consist of the following:
\begin{enumerate}
    \item Record the frequencies of the most significant peaks in the periodogram and compute the spectral window from Equation \ref{eq:spec_window_astro} to determine the main sidelobe of the spectral window of the time series.
    \item Add and subtract $f_s$ of the main sidelobe of the spectral window to the frequencies recovered with significant power. If the value lands at another peak with significant power, then it is possibly caused by a window alias.
    \item Perform a fit for each of these periodogram peaks and check the residual periodogram. If the true signal has been fitted correctly, then aliased peaks should disappear from the residual periodogram. 
    \item Recompute the periodogram with $K \ge 2$ harmonics per trial frequency (e.g. the marginal likelihood periodogram of \texttt{harv}, or the astrometric periodogram extended to $K$ harmonics). A peak that loses its rank when the second harmonic is added is a candidate alias.
\end{enumerate}

We recommend incorporating these steps as part of the period search pipelines applied to the DR4 astrometric time series. However, while the spectral window peaks along with the sky location of the source can serve as a good predictor of aliases, there are still other sources of wrong periods and false-positives that will not follow the same pattern. More complicated combinations of orbits (e.g. eccentricity,  multiple companions, and systematic uncertainties) will complicate the picture even further when attempting to explain the physical origin of the signals found in the time series. The DR4 astrometric time series will have profound implications in the field of exoplanets, but because of their novelty we need a thorough and careful analysis of these new planet discoveries to ensure an accurate understanding of exoplanet populations.

\begin{acknowledgements}
This work has made use of data from the European Space Agency (ESA) mission Gaia (\url{https://www.cosmos.esa.int/gaia}), processed by the Gaia Data Processing and Analysis Consortium (DPAC, \url{https://www.cosmos.esa.int/web/gaia/dpac/consortium}). This project was developed in part at the 2026 Gaia Relay in New York City, hosted by the Center for Computational Astrophysics of the Flatiron Institute. This work used computing resources and data services provided by the Flatiron Institute, including the Gaia DR4 mirror and computing infrastructure supported by the Scientific Computing Core at the Flatiron Institute, a division of the Simons Foundation.
\end{acknowledgements}

\bibliography{biblio}{}
\bibliographystyle{aasjournalv7}



\end{document}